\documentclass[twocolumn,aps,10pt,superscriptaddress,floatfix]{revtex4-2}

\usepackage{amsmath}
\usepackage{amssymb}
\usepackage{amsfonts}
\usepackage{mathrsfs}
\usepackage{graphicx}

\newcommand{\sgn}{\mathrm{sgn}}
\newcommand{\sinc}{\mathrm{sinc}}
\newcommand{\DD}{\mathcal{D}}
\newcommand{\NN}{\mathcal{N}}
\newcommand{\rr}{\vec{r}}
\newcommand{\kk}{\vec{k}}
\newcommand{\kB}{k_{B}}
\newcommand{\TU}{T_{U}}
\newcommand{\NU}{N_{U}}
\newcommand{\GU}{G_{U}}
\newcommand{\NP}{N_{P}}
\newcommand{\hc}{\text{H.c.}}
\newcommand{\T}{\text{T}}
\newcommand{\dd}{\text{d}}
\newcommand{\LL}{{\mathcal L}}
\newcommand{\LLL}{\mathscr{L}}
\newcommand{\DDD}{\mathscr{D}}
\newcommand{\HH}{{\mathcal H}}

\newcommand{\av}[1]{\bar{#1}}
\newcommand{\tr}{\text{tr}}
\newcommand{\ppp}{\\[3pt]}
\newcommand{\nppp}{\nonumber\\[3pt]}
\newcommand{\sn}{\mathrm{sn}}
\newcommand{\cn}{\mathrm{cn}}
\newcommand{\dn}{\mathrm{dn}}
\newcommand{\am}{\mathrm{am}}

\begin{document}

\title{Detecting the Unruh effect with Landau levels at a magnetically stabilized laser node}

\author{Charles H.-T. Wang}
\affiliation{Department of Physics, University of Aberdeen, Aberdeen AB24 3UE, United Kingdom}

\author{Gianluca Gregori}
\affiliation{Department of Physics, University of Oxford, Oxford OX1 3PU, United Kingdom}

\author{Robert Bingham}
\affiliation{Rutherford Appleton Laboratory, Didcot, OX11 0QX, United Kingdom}

\author{Aidan Tarras}
\affiliation{Department of Physics, University of Aberdeen, Aberdeen AB24 3UE, United Kingdom}

\begin{abstract}
We study the Unruh effect for an electron driven by a laser standing wave and confined by a strong uniform magnetic field, whose Landau levels act as the detector. The detector obeys a Markovian master equation whose rates are given by a function of the orbit. For the orbit that a sinusoidal laser force actually produces, given in closed form by Jacobi elliptic functions, we evaluate this function with an exact average over the oscillation period. At weak coupling the result reproduces the exactly solved oscillator detector where the parameters overlap, and the temperature exceeds the Unruh value when the detector frequency is comparable to or larger than the proper oscillation frequency. The magnetic node of the standing wave, on which the orbit relies, is unstable for a free electron; the field stabilizes it only within bands of a Hill equation set by the proper acceleration and the cyclotron frequency. A CO$_2$ laser at a peak proper acceleration of $7\times10^{22}$~m/s$^2$ with a field of 1000~T stays in a stable band throughout a 3~ps pulse, at an Unruh temperature of about 300~K. With the electromagnetic coupling of the Landau dipole the pulse excites $2.5\times10^{-8}$ of the electrons, about seven times the scalar-model value, while the parametric excitation by the motion itself is reversible and more than ten orders of magnitude smaller, as nonlinear simulations of an electron sheet confirm. Keeping the electrons on the node requires a focal radius of 0.5--1~mm, or 70--290~J per beam, and then gives 10 to 70 excitations per pulse from $3\times10^8$ to $2\times10^9$ electrons. The remaining requirements are single-pulse energies ten times those of present picosecond CO$_2$ lasers, transverse optical access to the field, laser timing to 0.1~$\mu$s, axial confinement of the electrons, electrons cooled well below 77~K, and gated detection of the 10.7~$\mu$m photons.
\end{abstract}

\maketitle

\section{Introduction}

Unruh showed \cite{Unruh1976}, building on Refs.~\cite{Fulling1973, Davies1975}, that the Minkowski vacuum, as seen by an observer with constant proper acceleration $\alpha$, is a thermal state at the temperature
\begin{eqnarray}
\TU(\alpha)
=
\frac{\hbar\alpha}{2\pi}
\label{TU}
\end{eqnarray}
in units with $c=1$ and $\kB=1$.

A system with internal levels carried along such a worldline, an Unruh detector \cite{DeWitt1979, Audretsch1994, Doukas2013}, is driven towards equilibrium at $\TU(\alpha)$ by absorbing and emitting field quanta, and the radiation that accompanies this exchange is the Unruh radiation one may hope to measure.
Accelerated electrons and positrons have been proposed as detectors in a number of schemes \cite{Chen1999, Brodin2008, Crowley2012, Lynch2021, Hegelich2022, Gregori2024, Hessami2025}.
Electrons in circular motion were considered early on: the incomplete spin polarization of electrons in storage rings has been interpreted as an Unruh effect \cite{Bell1983, Bell1987, Unruh1998}, and an electron in a Penning trap was proposed as a detector \cite{Rogers1988}. For atoms in circular motion the effect can be large even at small acceleration \cite{Zhou2025}, with magnetic dipole transitions dominating over electric ones \cite{Janson2026}.
A direct laboratory detection is still lacking; the closest results so far are analogue simulations \cite{Hu2019}.

The case for a direct detection \cite{Crispino2008} reaches beyond quantum field theory in flat spacetime. The Unruh effect is the flat-space counterpart of Hawking radiation \cite{Hawking1974}, and so offers a laboratory route to the physics of black-hole evaporation and quantum gravity; it also shares its mechanism with particle creation by gravitational fields in the early Universe \cite{Ford1987}.

Laboratory accelerations are not uniform but oscillatory. For detectors on such orbits the effective temperature depends on the detector frequency and on the details of the motion, not on the acceleration alone \cite{Doukas2013, Lin2017, Good2020}. Doukas \textit{et al.} \cite{Doukas2013} and Lin \cite{Lin2017} solved exactly a harmonic-oscillator detector at finite coupling on the worldline of a charge in a laser standing wave \cite{Chen1999}, and found effective temperatures below the Unruh value at high acceleration and above it at low acceleration. In these works, as in Ref.~\cite{Chen1999}, the worldline is prescribed: whether a real charge stays on it is not addressed, and no physical detector, laser or field strength is specified.

In a previous preprint \cite{Wang2022} we derived the master equation of an Unruh detector on a general orbit from the influence functional, and proposed the Landau levels of an electron in a strong magnetic field as the detector, read out after the laser is switched off so that the Unruh radiation is not masked by the Larmor radiation. Here we complete that proposal in four respects. (i) We use the orbit actually produced by a laser standing wave, obtained in closed form, rather than a motion sinusoidal in proper time, and evaluate the function that sets its transition rates with an exact average over the period. (ii) We compare the result with the exactly solved detector of Refs.~\cite{Doukas2013, Lin2017}. (iii) We show that the magnetic node of the standing wave is unstable unless the uniform magnetic field lies in certain bands, find these bands from a Hill equation, and identify a stable design point at existing field strengths. (iv) We estimate the signal of an electron sheet and derive the experimental requirements it implies.

\section{Unruh detector on a general orbit}
\label{sec-detector}

The detector model and its master equation were derived in Ref.~\cite{Wang2022} from the influence functional of the field, treated to second order in the cumulant expansion for a Gaussian reservoir \cite{Breuer2002, Oniga2016}. We collect here the results used below; the derivation is outlined in Appendix~\ref{app-derivation}. The detector is a point system with level spacing $\hbar\omega_0$, carried along a worldline $x(\tau)=(t(\tau),\rr(\tau))$ with proper time $\tau$. It couples to a massless scalar field $\phi$, in its vacuum in the laboratory frame, through the interaction Hamiltonian density $-\phi\,Q$ with
\begin{eqnarray}
Q(x)
=
\sqrt{\hbar}
\int\dd\tau\,
\delta^4(x-x(\tau))\,
\big(q^\dag e^{i\omega_0\tau}+q\,e^{-i\omega_0\tau}\big),
\label{PARHI}
\end{eqnarray}
where $q$ and $q^\dag$ lower and raise the detector level. The electromagnetic case follows by replacing $\phi$ with the vector potential and $Q$ with the current density \cite{Breuer2002}; we return to it for the Landau levels in Sec.~\ref{sec-landau}.

At weak coupling, and coarse-grained over times long compared with the correlation time of the field along the orbit, the reduced density matrix obeys, after the Lamb-shift terms are absorbed into the detector Hamiltonian,
\begin{eqnarray}
\dot{\rho}
=
\omega_0
\big\{
U(\omega_0)\,
\DDD[q]
+
U(-\omega_0)\,
\DDD[q^\dag]
\big\}\rho ,
\label{accdisi4r2}
\end{eqnarray}
with $\dot\rho=\dd\rho/\dd\tau$ and $\DDD[q]\rho=q\rho q^\dag-\tfrac12\{q^\dag q,\rho\}$. All dependence on the motion sits in the dimensionless rate function
\begin{eqnarray}
U(\omega)
=
\frac{1}{16\pi^3|\omega|}\,
\tilde{I}(\omega),
\label{Ufunc}
\end{eqnarray}
where $\tilde I$ is the Fourier transform in $s$, coarse-grained over $\tau$, of the vacuum correlation of the field along the orbit,
\begin{eqnarray}
I(s,\tau)
&=&
\int\!\dd\Omega(\kk)\,
\int_0^\infty\!\dd\omega\,\omega
\nppp&&
\times\;
e^{i[\omega(t(\tau) - t(\tau-s))-\kk\cdot(\rr(\tau) - \rr(\tau-s))]}.
\label{Ifunc}
\end{eqnarray}
With the transition factor and occupation
\begin{eqnarray}
\GU(\omega)
&=&
U(\omega)-U(-\omega),
\nppp
\NU(\omega)
&=&
\frac{U(-\omega)}{\GU(\omega)},
\label{GU}
\end{eqnarray}
Eq.~\eqref{accdisi4r2} takes the familiar quantum-optical form $\dot\rho=\omega_0\GU\{(1+\NU)\DDD[q]+\NU\DDD[q^\dag]\}\rho$, evaluated at $\omega_0$: $\GU$ rescales the spontaneous decay and $\NU$ plays the role of a photon occupation. The stationary state is diagonal in the detector levels and thermal, at the generalized Unruh temperature
\begin{eqnarray}
T(\omega)
=
\frac{\hbar\omega}{\ln[{U(\omega)}/{U(-\omega)}]},
\label{Tef}
\end{eqnarray}
taken at $\omega=\omega_0$. For equally spaced levels, such as the Landau levels of Sec.~\ref{sec-landau}, the populations are $\rho_n=(1-e^{-\hbar\omega_0/T})\,e^{-n\hbar\omega_0/T}$. Since $U(\pm\omega_0)$ depend only on the orbit and on $\omega_0$, the same temperature applies to a two-level detector.

For uniform acceleration $\alpha$ the Rindler worldline \cite{Rindler1969} gives
\begin{eqnarray}
U(\omega,\alpha)
&=&
\sgn(\omega)\,\big[1+\NP(\omega,\TU(\alpha))\big],
\nppp
\NP(\omega,T)
&=&
\frac1{e^{\hbar\omega/T}-1},
\label{UNP}
\end{eqnarray}
with the Planck function continued to negative $\omega$ through $-\NP(-\omega,T)=1+\NP(\omega,T)$. Hence $\GU=1$, $\NU=\NP(\omega,\TU(\alpha))$ and $T=\TU(\alpha)$ of Eq.~\eqref{TU} for every $\omega_0$, which is Unruh's result \cite{Unruh1976}. On any other orbit $\GU$, $\NU$ and $T$ depend on $\omega_0$ and on the details of the motion.

\section{Detector on a periodic orbit}

Let the orbit be periodic in proper time, $\rr(\tau+\tau_\alpha)=\rr(\tau)$, with period $\tau_\alpha=2\pi/\omega_\alpha$, and let $\av{p}$ denote the average of a quantity $p$ over one period. The laboratory time then splits into a secular and a periodic part,
\begin{eqnarray*}
t(\tau)
=
\av{\gamma} \tau + \xi(\tau),
\end{eqnarray*}
with $\gamma=\dd t/\dd\tau$ the Lorentz factor and $\xi(\tau+\tau_\alpha)=\xi(\tau)$. In units $\omega_\alpha=1$, so that $\tau_\alpha=2\pi$, Eq.~\eqref{Ifunc} reads
\begin{eqnarray*}
I(s,\tau)
=
\int_0^\infty\dd\omega\,
\omega\,f(s,\omega,\tau)\,
e^{i\,\av{\gamma}\,\omega s}
\end{eqnarray*}
with the angular factor
\begin{eqnarray*}
f(s,\omega,\tau)
=
\!\int\!\dd\Omega(\kk)\,
e^{i[
\omega(\xi(\tau)-\xi(\tau-s))
-
\kk\cdot(\rr(\tau)-\rr(\tau-s))
]}.
\end{eqnarray*}
Because $\xi$ and $\rr$ are periodic, the period average $\av{f}(s,\omega)$ has an even real part and an odd imaginary part in $s$. Its Fourier coefficients $f_n(\omega)$, defined by $\av{f}(s,\omega)=\sum_n f_n(\omega)\,e^{ins}$ on an interval of length $2\pi$ in $s$, are therefore real for every integer $n$, and the rate function \eqref{Ufunc} of the master equation \eqref{accdisi4r2} becomes
\begin{eqnarray}
U(\omega)
=
\frac{1}{4\pi|\omega|\av{\gamma}^2}\,
\sum_{n < \omega}
(\omega - n)\,
f_n\Big(\frac{\omega - n}{\av{\gamma}}\Big).
\label{I1w0Ar2b}
\end{eqnarray}
Each term describes the exchange of a field quantum of laboratory frequency $(\omega-n)/\av{\gamma}$, with $n$ quanta of the oscillation supplied ($n<0$) or absorbed ($n>0$) by the motion. For $\omega<0$, that is excitation of the detector, only $n<-|\omega|$ contributes: the excitation always comes with the emission of a field quantum, and the energy is drawn from the motion.

\textit{Exact period average for linear motion}.
For motion along a line, $\rr(\tau)=(0,0,z(\tau))$, the angular integral gives $f=4\pi\,e^{i\omega\Delta\xi}\sinc(\omega\Delta z)$ with $\Delta\xi=\xi(\tau)-\xi(\tau-s)$ and $\Delta z=z(\tau)-z(\tau-s)$. Writing $4\pi\sinc(\omega\Delta z)=2\pi\int_{-1}^{1}\dd\sigma\,e^{i\sigma\omega\Delta z}$ factorizes the integrand as $g_\sigma(\tau)\,g^*_\sigma(\tau-s)$ with
\begin{eqnarray}
g_\sigma(\tau)
=
e^{i\omega[\xi(\tau)+\sigma z(\tau)]}
=
\sum_n A_n(\omega,\sigma)\,e^{in\tau}.
\label{gsig}
\end{eqnarray}
The period average then gives the Fourier coefficients in closed form,
\begin{eqnarray}
f_n(\omega)
=
2\pi\int_{-1}^{1}\dd\sigma\,\big|A_n(\omega,\sigma)\big|^2 ,
\label{fnexact}
\end{eqnarray}
which are manifestly positive. This replaces an average over sampled values of $\tau$, which leaks the high harmonics of the motion into the small coefficients and fails for $U(-\omega)$ when it is exponentially small. With Eq.~\eqref{fnexact}, $U(-\omega)$ is resolved down to about $10^{-27}$ in machine precision. In the results below the $\tau$ integrals use 1024 samples per period and the $\sigma$ integral 128 Gauss--Legendre nodes; harmonics $|n|\le160$ are kept, and the coefficients are tabulated for field frequencies up to $50\,\omega_\alpha$ in steps of $0.1\,\omega_\alpha$ and for $\alpha$ from 0 to $c\,\omega_\alpha$ in steps of $0.025\,c\,\omega_\alpha$, and interpolated between. Results are shown only where $U(-\omega)$ stays above the precision floor.

\section{Electron driven by a laser standing wave}
\label{sec-orbit}
Two counter-propagating laser beams along $x$, linearly polarized along $z$, form a standing wave with
\begin{eqnarray}
E_z &=& E_L\cos(k_L x)\sin(\omega_L t),
\nppp
B_y &=& \frac{E_L}{c}\sin(k_L x)\cos(\omega_L t)
\label{standing}
\end{eqnarray}
and $k_L=\omega_L/c$. On the plane $x=0$ the magnetic field vanishes and an electron at rest experiences the force $f\sin(\omega_L t)$ along $z$, with $f=eE_L$. Its motion is one-dimensional, and the drive strength is measured by
\begin{eqnarray}
a=\frac{f}{m c\,\omega_L}.
\label{adef}
\end{eqnarray}
The periodic, zero-mean solution of $\dd p/\dd t=f\sin(\omega_L t)$ is
\begin{eqnarray}
p=-mca\cos(\omega_L t),\quad
z(t)=-\frac{c}{\omega_L}\arcsin\frac{a\sin(\omega_L t)}{\sqrt{1+a^2}} .
\label{zt}
\end{eqnarray}
In proper time the orbit is given by Jacobi elliptic functions of modulus $k=a/\sqrt{1+a^2}$:
\begin{eqnarray}
\omega_L t &=& \am(u,k),\qquad
z = -\frac{c}{\omega_L}\arcsin\!\big[k\,\sn(u,k)\big],
\nppp
\gamma &=& \frac{\dn(u,k)}{k'},\qquad
u=\frac{2K\omega_\alpha\tau}{\pi},
\label{ztau}
\end{eqnarray}
with $k'=\sqrt{1-k^2}$ and $K=K(k)$ the complete elliptic integral of the first kind. The proper oscillation frequency and the proper acceleration are
\begin{eqnarray}
\omega_\alpha &=& \frac{\pi\,\omega_L}{2k'K}=\av{\gamma}\,\omega_L,
\nppp
\alpha(\tau) &=& \alpha\,\sn(u,k),\qquad \alpha=a c\,\omega_L=\frac{f}{m},
\label{alphaomega}
\end{eqnarray}
so that the peak proper acceleration equals the Newtonian value $f/m$ for every drive strength. Conversely, $k$ follows from $(\alpha,\omega_\alpha)$ through $kK(k)=\pi\alpha/(2c\,\omega_\alpha)$, which has a unique root. In the Newtonian limit $a\ll1$, that is $\alpha\ll c\,\omega_\alpha$, the orbit reduces to a motion sinusoidal in proper time, $z=-(a c/\omega_L)\sin(\omega_L\tau)$. The worldline \eqref{ztau} is the one used, without derivation in proper time, in Refs.~\cite{Chen1999, Doukas2013, Lin2017}.

\section{Unruh temperature on the driven orbit}
\label{sec-results}
\begin{figure}[tb]
\includegraphics[width=\linewidth]{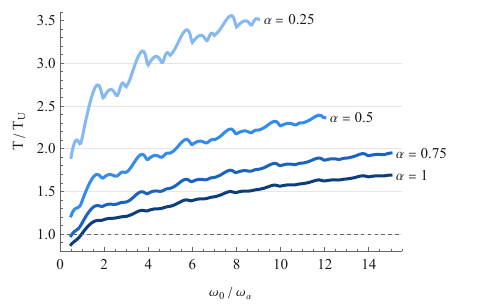}
\caption{Temperature of the detector on the driven orbit, in units of the Unruh temperature at the peak proper acceleration, against the detector frequency, for $\alpha=0.25$ to 1 (units of $c\,\omega_\alpha$). Dashed: $T=\TU$. The ripples with period one are the harmonics of the motion. The curves end where $U(-\omega_0)$ reaches the numerical floor of about $10^{-27}$.}
\label{fig-T}
\end{figure}

We evaluate Eqs.~\eqref{I1w0Ar2b} and \eqref{fnexact} on the orbit \eqref{ztau}, in units $c=\hbar=\kB=\omega_\alpha=1$, and express the temperature \eqref{Tef} relative to the Unruh value $\TU(\alpha)=\alpha/2\pi$ at the peak proper acceleration. Figure~\ref{fig-T} shows the result.

At $\alpha=1$ the ratio is $1.01$ at $\omega_0=1$ and rises to $1.28$, $1.49$ and $1.69$ at $\omega_0=4$, $8$ and $15$. At smaller accelerations it is larger: $1.39$ to $2.36$ for $\omega_0=1$ to $12$ at $\alpha=0.5$, and $2.1$ to $3.4$ for $\omega_0=1$ to $8$ at $\alpha=0.25$. The transition factor $\GU$ of Eq.~\eqref{GU} differs from its value for an inertial detector by less than $10^{-6}$ at all these points (by $4\times10^{-4}$ at $\alpha=1$, $\omega_0=15$, where the cut-off in field frequency is felt): the motion leaves the spontaneous decay unchanged and enters only through the occupation $\NU$ of Eq.~\eqref{GU}, which at $\alpha=1$ falls from $2.0\times10^{-3}$ at $\omega_0=1$ to $2.9\times10^{-9}$, $2.2\times10^{-15}$ and $6.6\times10^{-25}$ at $\omega_0=4$, 8 and 15, and at $\omega_0=1$ is $1.2\times10^{-4}$ and $7.2\times10^{-6}$ for $\alpha=0.5$ and $0.25$.

\textit{Comparison with the exactly solved oscillator detector.}
Doukas \textit{et al.} \cite{Doukas2013} solved a harmonic-oscillator detector exactly at finite coupling (coupling 0.01, cut-offs 20) on the same worldline, and scaled temperatures by the period-mean proper acceleration $\bar a$, with $\bar a/\alpha=0.640$, $0.650$, $0.687$ at $\alpha=0.25$, $0.5$, $1$. Their high-frequency case ($\omega_L=20$, $\omega_0=2.3$, $\bar a=5$ to $15$ in their units) corresponds to $\alpha=0.37$ to $0.90$ and $\omega_0\approx0.1$ in ours. Table~\ref{tab-doukas} compares the two. Our values lie 4 to 10\% below theirs, which is the offset of their uniformly accelerated reference detector at finite coupling; relative to that reference the two agree to about 0.02. Lin \cite{Lin2017} reports $T=1.676$ at $\bar a=10$ ($\omega_L=3.277$, $\omega_0=2.3$), a factor $1.053$ above $\bar a/2\pi$; our weak-coupling value there, outside the table and computed by direct summation, is $1.6275$, a factor $1.023$, or about 1\% above his value once the same offset is removed.

\begin{table}[tb]
\caption{Temperature on the driven orbit compared with Doukas \textit{et al.} \cite{Doukas2013} on the worldline of Ref.~\cite{Chen1999}, with $\omega_L=20$, $\omega_0=2.3$ in their units. Their values are read from their Fig.~8 ($\pm0.002$); the last column is their value divided by that of their uniformly accelerated detector.}
\label{tab-doukas}
\begin{ruledtabular}
\begin{tabular}{cccccc}
$\bar a$ & $\omega_0/\bar a$ & $T/\bar a$ (here) & $T/\bar a$ \cite{Doukas2013} & $2\pi T/\bar a$ (here) & ratio \cite{Doukas2013}\\
\hline
5  & 0.460 & 0.1717 & 0.191 & 1.079 & 1.06\\
7  & 0.329 & 0.1560 & 0.168 & 0.980 & 0.99\\
10 & 0.230 & 0.1465 & 0.155 & 0.921 & 0.93\\
15 & 0.153 & 0.1425 & 0.148 & 0.895 & 0.91\\
\end{tabular}
\end{ruledtabular}
\end{table}

The temperature falls below the Unruh value at high acceleration and exceeds it when $\omega_0$ is comparable to or larger than the proper oscillation frequency, in agreement with Refs.~\cite{Doukas2013, Lin2017} where the parameters overlap; our results extend to $\omega_0/\bar a$ well above one, which these works do not reach.

\section{Stability of the magnetic node}
\label{sec-stability}
The orbit of Sec.~\ref{sec-orbit} requires the electron to stay on the plane $x=0$. For a free electron this plane is unstable: a displaced electron meets the field $B_y\simeq(E_L k_L x/c)\cos(\omega_L t)$, whose force on the fast motion along $z$ pushes it away from the electric antinode (the ponderomotive force). At relativistic intensities the dynamics in a standing wave is richer still \cite{Bauer1995, Kaplan2005, Gonoskov2014}. We now add the uniform field $B_0$ along $z$ that provides the Landau levels of Sec.~\ref{sec-landau} and ask whether it stabilizes the plane.

The field $B_0$ does not act on the motion along $z$, since the velocity is parallel to it. The fields do not depend on $y$, so the canonical momentum $p_y+eB_0x$ is conserved; with it $y$ drops out and only drifts slowly within the plane. The longitudinal perturbation is neutral. To first order in $x$, in proper time,
\begin{eqnarray}
\frac{\dd^2x}{\dd\tau^2}+\Big[\omega_c^2-\frac{\omega_L^2u_z^2}{c^2}\Big]x=0,
\qquad u_z=\frac{\dd z}{\dd\tau},
\label{hill0}
\end{eqnarray}
with $\omega_c=eB_0/m$. On the orbit $u_z=-ac\,\cn(u,k)$, so in units $c=\omega_\alpha=1$
\begin{eqnarray}
x''+\Big[\omega_c^2-\alpha^2\,\cn^2\Big(\frac{2K\tau}{\pi},k\Big)\Big]x=0 .
\label{hill}
\end{eqnarray}
This is a Hill equation \cite{Magnus1966} with period $\pi$, whose parameters are the peak proper acceleration and the cyclotron frequency, which is also the detector frequency $\omega_0$ of the Landau levels. With $M$ the monodromy matrix over one period, the motion is stable if $|\tr M|/2<1$; otherwise a displacement grows by $\exp(2\,\mathrm{arccosh}|\tr M/2|)$ per laser cycle. Averaging $\cn^2$ over a period suggests stability for $\omega_c^2>\alpha^2\langle\cn^2\rangle=\alpha^2(E-k'^2K)/(k^2K)$, but near threshold the parametric resonances at integer $\omega_c$ dominate and this estimate is unreliable.

\begin{figure}[tb]
\includegraphics[width=\linewidth]{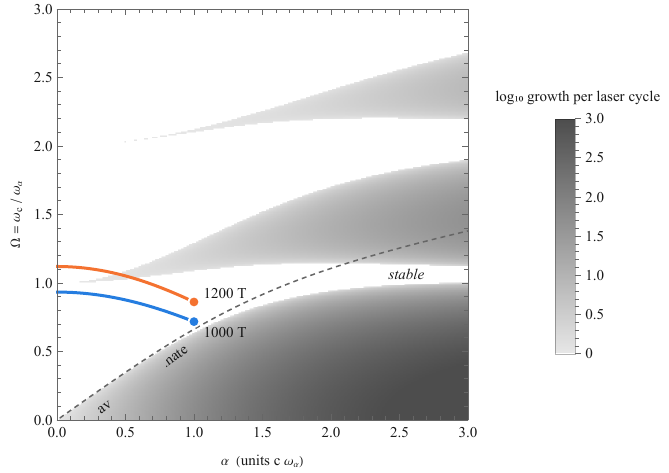}
\caption{Stability of the magnetic node, Eq.~\eqref{hill}, from the Floquet multipliers. Grey: $\log_{10}$ of the growth factor of a displacement per laser cycle; white: stable. Dashed: the averaged estimate, which fails near the resonance tongues. Coloured lines: the path followed during the rise of a CO$_2$ pulse at fixed field, from $a=0$ to the design point $\alpha=1$ (dots): at 1000~T, $\omega_c/\omega_\alpha$ falls from 0.93 to 0.72 inside the stable region; at 1200~T it falls from 1.12 to 0.86 and crosses the first tongue on the way.}
\label{fig-stability}
\end{figure}

Figure~\ref{fig-stability} shows the result. At large accelerations, $\alpha\gtrsim1.5$, the node is stable only within narrow bands near integer multiples of the proper oscillation frequency, $\omega_c\approx0.98$--$1.14$, $1.80$--$2.20$, and so on. The region $\alpha\le1$, $\omega_0\ge1$ of Sec.~\ref{sec-results}, where $T\ge\TU$, is stable except for thin tongues just above $\omega_c=1$ and $2$; below $\omega_c\approx0.64\,\alpha$ the motion is unstable.

\section{Landau levels as the detector}
\label{sec-landau}

A free electron has no internal levels, so the detector must come from a confining field. For the levels to serve as a detector they should not depend on the motion that produces the acceleration. A uniform magnetic field parallel to a linear acceleration meets this requirement: the Lorentz force of $\vec B_0$ vanishes on the motion along it, and the Landau levels in the transverse plane are set by $\vec B_0$ alone. The separation is only approximate. As shown in Sec.~\ref{sec-stability}, the term $\alpha^2\cn^2$ of Eq.~\eqref{hill} modulates the transverse oscillator, which is the detector itself, and can drive transitions without field quanta. For smooth pulses in a stable band this parametric excitation is reversible and many orders of magnitude below the excitation by the Unruh effect (see the design point below), so the levels may be treated as independent of the motion.

\begin{figure}[tb]
\includegraphics[width=\linewidth]{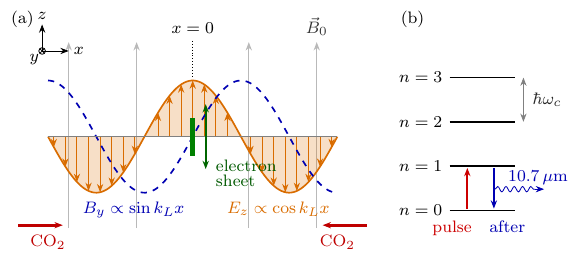}
\caption{(a) Two counter-propagating CO$_2$ laser beams along $x$ form a standing wave; shown are the amplitude profiles of $E_z$ and $B_y$. A sheet of electrons on the magnetic node $x=0$ is driven along $z$, parallel to the uniform field $\vec B_0$. (b) The Landau levels of each electron act as the detector: the Unruh effect excites them during the pulse, and the excitation decays after the pulse by emitting a cyclotron photon at $10.7~\mu$m (for $B_0=1000$~T).}
\label{fig-1}
\end{figure}

The arrangement is sketched in Fig.~\ref{fig-1}. We first describe an electron of charge $e$ and mass $m$ at rest in the field $\vec B_0$ along $z$, with cyclotron frequency $\omega_c=eB_0/m$, and its spontaneous decay; the drive along $z$ is added afterwards.

The motion in the $x$--$y$ plane is quantized into Landau levels. With $X=x/x_c$, $Y=y/x_c$ and the length $x_c=\sqrt{\hbar/m\omega_c}$, we use the two sets of ladder operators
\begin{eqnarray*}
q
&=&
\tfrac{1}{\sqrt{2}}\,\big[
\big(
\tfrac{X}{2}
+
\partial_X
\big)
-
i\big(
\tfrac{Y}{2}
+
\partial_Y
\big)
\big]
\ppp
b
&=&
\tfrac{1}{\sqrt{2}}\,\big[
\big(
\tfrac{X}{2}
+
\partial_X
\big)
+
i\big(
\tfrac{Y}{2}
+
\partial_Y
\big)
\big]
\end{eqnarray*}
with $[q,q^\dag]=[b,b^\dag]=1$. The Hamiltonian involves only the first set,
\begin{eqnarray*}
H_S
&=&
\hbar\omega_c \big(q^\dag q + \tfrac{1}{2}\big),
\end{eqnarray*}
while $b$ and $b^\dag$ move the centre of the cyclotron orbit without changing the energy. The operator $q$ is therefore the detector operator of Sec.~\ref{sec-detector}, with $\omega_0=\omega_c$; the letter $a$ remains the drive strength of Eq.~\eqref{adef}.

In the dipole approximation the levels couple to the quantized radiation field $\vec E_R$ through $H_I=-\vec D\cdot\vec E_R$, with the transverse dipole $\vec D=e(x,y,0)$. For an electron at rest in a thermal field at temperature $T$, the formalism of Sec.~\ref{sec-detector} gives
\begin{eqnarray}
\dot{\rho}
=
\Gamma_c
\big\{
(1 + N(\omega_c))\,\DDD[q]
+
N(\omega_c)\,\DDD[q^\dag]
\big\}\rho ,
\label{maseqa}
\end{eqnarray}
with the thermal occupation $N(\omega_c)=\NP(\omega_c,T)$ and the spontaneous decay rate
\begin{eqnarray}
\Gamma_c
=
\frac{e^2\omega_c^2}{3\pi\epsilon_0 m c^3}
\label{Gamc}
\end{eqnarray}
(SI units), which in the classical limit reproduces the Larmor radiation of a charge on a circular orbit.

Now let the laboratory field be the vacuum, $T=0$, and drive the electron with the standing wave of Sec.~\ref{sec-orbit}. Along the driven orbit the vacuum acts on the Landau levels as a thermal bath, and their decay acquires a stimulated and an absorptive part: this is the Unruh radiation. Its master equation is Eq.~\eqref{maseqa} with
$\Gamma_c\to\Gamma_U =\Gamma_c\,\GU(\omega_c,\alpha)$,
$N(\omega)\to\NU(\omega,\alpha)$ and
$T\to T(\omega,\alpha)$.

\begin{figure}[tb]
\includegraphics[width=\linewidth]{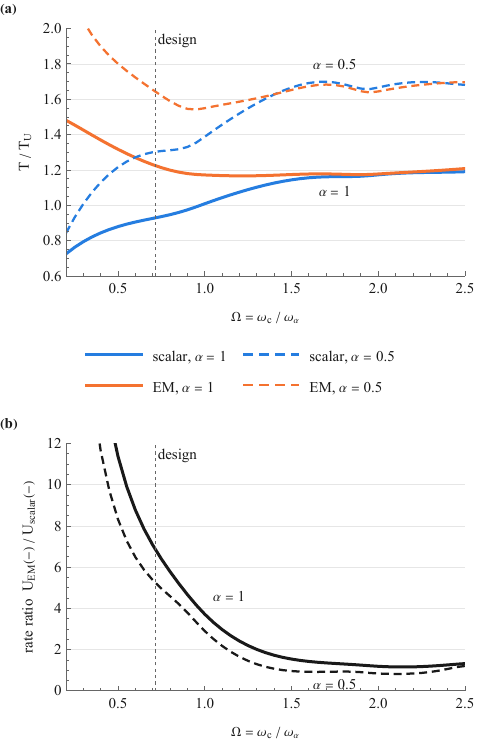}
\caption{Response of the Landau detector on the driven orbit against its frequency $\omega_0=\omega_c$ (units of the proper oscillation frequency $\omega_\alpha$), for $\alpha=1$ (solid) and $\alpha=0.5$ (dashed). (a) Temperature $T=\omega_0/\ln[U(+)/U(-)]$ in units of $\TU=\alpha/2\pi$, for the scalar and the electromagnetic (dipole) coupling, Eqs.~\eqref{I1w0Ar2b} and \eqref{UEM}. (b) Ratio of the excitation rates of the two couplings. Dotted vertical line: the design point $\omega_0=0.72$ ($1000$~T, CO$_2$ laser, $\alpha=1$). Two independent numerical methods agree to $4\times10^{-6}$ at the points compared.}
\label{fig-rates}
\end{figure}

\textit{Electromagnetic coupling}.
The functions $U$ of Secs.~\ref{sec-orbit}--\ref{sec-results} are those of the scalar model. For the Landau levels the coupling is that of the dipole $\vec D=e(x,y,0)$ to the electric field in the electron's rest frame, $\vec E'=\gamma(\vec E+\vec v\times\vec B)$, which for the motion along $z$ leaves $\vec D$ unchanged. Summing over the two polarizations of a mode with direction cosine $\mu$ along $z$, the weight of the mode becomes $\tfrac14(1+\mu)^2|(u_t-u_z)\cdots|^2+\tfrac14(1-\mu)^2|(u_t+u_z)\cdots|^2$ with the proper velocities $u_t=\gamma$ and $u_z=\dd z/\dd\tau$, the field spectrum carries $\omega^3$ instead of $\omega$, and Eqs.~\eqref{I1w0Ar2b} and \eqref{fnexact} are replaced by
\begin{eqnarray}
U_\text{EM}(\omega)
&=&
\frac{3}{8\pi|\omega|^3\av{\gamma}^4}
\sum_{n<\omega}(\omega-n)^3\,
f^\text{EM}_n\Big(\frac{\omega-n}{\av{\gamma}}\Big),
\label{UEM}
\ppp
f^\text{EM}_n
&=&
2\pi\!\int_{-1}^{1}\!\dd\mu\,
\Big[\tfrac{(1+\mu)^2}{4}\big|A_n[(u_t-u_z)g_{-\mu}]\big|^2
\nppp&&
+\tfrac{(1-\mu)^2}{4}\big|A_n[(u_t+u_z)g_{-\mu}]\big|^2\Big],
\label{fnEM}
\end{eqnarray}
where $A_n[h]$ denotes the Fourier coefficients of $h(\tau)$ and $g_\sigma$ is given by Eq.~\eqref{gsig}. For uniform acceleration the same weights give the inertial correlator times $[(\alpha s/2)/\sinh(\alpha s/2)]^4$, hence $U_\text{EM}=(1+\alpha^2/\omega^2)\,U$ with $U$ of Eq.~\eqref{UNP}: the known result for an accelerated atom in the electromagnetic vacuum \cite{Zhu2006}, with the temperature unchanged. On the driven orbit the two couplings agree for $\omega_0\gtrsim2\alpha$ (e.g. $T/\TU=1.17$ and $1.18$ at $\alpha=1$, $\omega_0=2$), so that the comparison of Sec.~\ref{sec-results} is unaffected, but they differ for $\omega_0\lesssim\alpha$, where the electromagnetic response is larger (Fig.~\ref{fig-rates}): at the design point below, $\omega_0=0.72$, the electromagnetic excitation rate is 6.8 times the scalar one and $T/\TU=1.22$ instead of $0.93$.

\textit{Design point}.
A CO$_2$ laser \cite{Haberberger2010} ($\omega_L=1.884\times10^{14}$~rad/s, wavelength $10~\mu$m) with $a=1.30$ gives $\av\gamma=1.30$, $\omega_\alpha=2.45\times10^{14}$~rad/s, peak proper acceleration $\alpha=7.3\times10^{22}$~m/s$^2$ (that is $\alpha=1$ in units $c\,\omega_\alpha$) and $\TU=298$~K. One unit of $\omega_c/\omega_\alpha$ corresponds to $B_0=1393$~T. At this $\alpha$ the node is stable for $B_0=891$--$1517$~T and $1804$--$2922$~T, so the fields of Ref.~\cite{Nakamura2018}, $1000$~T ($\omega_c=0.72$, $|\tr M|/2=0.50$) and $1200$~T ($\omega_c=0.86$, $|\tr M|/2=0.28$), are both stable at full drive. The pulse, however, ramps the drive up from zero at fixed field, and with it $\omega_c/\omega_\alpha=(\omega_c/\omega_L)/\av\gamma$ falls. At 1000~T it goes from $0.93$ to $0.72$ without meeting an unstable band; at 1200~T it starts at $1.12$ and crosses the first tongue near $\alpha\approx0.5$, where a displacement is amplified during the ramp (by factors of 22 and 330 for Gaussian pulses of 45 and 90 cycles). We therefore take $B_0=1000$~T. There the electromagnetic function \eqref{UEM} gives $U(\omega_c)=2.14$, $U(-\omega_c)=0.054$, hence $T/\TU=1.22$, $\GU=2.09$ and $\NU=0.026$, and $\tau_U=1/\Gamma_U=1.2~\mu$s; the scalar model would give $T/\TU=0.93$, $\GU=1.00$ and $\NU=0.0079$, an excitation rate $6.8$ times smaller.

\textit{Parametric excitation}.
The term $\alpha^2\cn^2$ in Eq.~\eqref{hill} modulates the detector itself and drives transitions $n\to n+2$ without any field quanta. Since the dynamics is linear, the quantum evolution follows from the classical solutions: for an electron starting in the Landau ground state, the residual excitation after the pulse is the Bogoliubov coefficient $|\beta|^2$ of the mode function projected onto the free oscillator. A guiding centre at a distance $X_0$ from the node adds a linear drive, whose residual coherent excitation scales as $(X_0/l_B)^2$, with $l_B=\sqrt{\hbar/eB_0}=0.81$~nm. For Gaussian pulses at 1000~T both fall exponentially with the pulse length: $|\beta|^2=10^{-5}$, $4\times10^{-12}$ and below $2\times10^{-21}$ for 20, 45 and 90 cycles FWHM, and the coherent part per $(X_0/l_B)^2$ likewise. The excitation by the Unruh effect in the same pulses, integrated over the envelope with the electromagnetic rate, is $2.5\times10^{-8}$ per electron for 90 cycles (3~ps) and half that for 45 cycles ($4.0\times10^{-9}$ and $2.0\times10^{-9}$ in the scalar model). Integrating the rate over the envelope is accurate: the first-order transition probability computed directly on the whole pulsed worldline, from the electron at rest through the pulse and back, with no rate or period average assumed, agrees with it to $2\times10^{-5}$ (90 cycles), $8\times10^{-5}$ (45 cycles) and $1.6\times10^{-3}$ even for a 10-cycle pulse (scalar coupling); switch-on and switch-off transients are negligible. For a 3~ps pulse the parametric and coherent excitations are therefore negligible; at 1.5~ps the guiding centre must lie within about 20~nm of the node. A smooth envelope is essential: a $\sin^2$ envelope, whose second derivative jumps at the ends, leaves $|\beta|^2\approx10^{-7}$, and an abrupt switch-on leaves excitations of order one.

\textit{Electron sheet}.
The signal grows with the number of electrons. For a thin sheet of electrons on the node plane, the space-charge field, reduced by the magnetic attraction of the parallel currents, adds $-\omega_p^2/\gamma$ to the bracket of Eq.~\eqref{hill} and lowers the Landau frequency to $(\omega_c^2-\omega_p^2)^{1/2}$ before the pulse. At the design point the node remains stable up to $\omega_p/\omega_L=0.47$ (density $2.5\times10^{24}$~m$^{-3}$); at $\omega_p/\omega_L=0.3$ ($10^{24}$~m$^{-3}$) the parametric excitation after a 3~ps pulse stays below $10^{-19}$ and the coherent one below $10^{-10}$ for a sheet $0.2~\mu$m thick. These linear estimates are confirmed, and are conservative, in a full nonlinear integration of the Lorentz force in the standing wave and $B_0$, with the sheet ($\omega_p/\omega_L=0.3$, $0.2~\mu$m thick, centred $0.1~\mu$m off the node) represented by 21 to 41 interacting charged planes (electric repulsion and magnetic attraction of their currents). During a 3~ps pulse the electrons swing out to $0.59~\mu$m from the node and return to their starting planes; the Landau excitation left is $10^{-19}$ per electron (at the numerical floor; the same for $\omega_p/\omega_L=0.45$), and $10^{-10}$ for 1.5~ps. For a single electron the nonlinear result agrees with the linear one at 1~nm offset and falls below it at larger offsets, the nonlinear detuning suppressing the resonance. The number of electrons is limited by the size of the focal spot (next paragraph): a sheet $16~\mu$m wide in $y$ and $100~\mu$m long in $z$ holds $3\times10^8$ electrons and yields about 10 excitations per pulse ($3.1\times10^{-8}$ per electron, 21\% more than for a single electron because the space charge lowers the Landau frequency to $0.88\,\omega_L$; the electromagnetic factor of the bare frequency is used, which slightly underestimates it), with a focal radius $w_0=0.5$~mm, i.e.\ 70~J per beam in a single smooth 3~ps pulse; with $w_0=1$~mm (290~J) the sheet can be $60\times200~\mu$m$^2$, $2\times10^9$ electrons and about 70 excitations.

\textit{Focal spot, radiation reaction and field drift}.
In a focus of radius $w_0$ the ponderomotive potential, $(\bar\gamma-1)mc^2\approx0.3\,mc^2$ on axis, pushes the electrons outwards. Along $y$ the push combines with $B_0$ into a drift along $x$, off the node; along $z$, parallel to $B_0$, nothing confines them, and the axis is an unstable equilibrium. Single-electron integrations in a paraxial focused standing wave with $B_0=1000$~T show that a focus of $w_0=25~\mu$m (the spot implied by a sheet of $50\times50~\mu$m$^2$) expels every electron along $z$ within the pulse. With $w_0=0.5$~mm an electron starting $8~\mu$m off axis in $y$ moves at most $0.10~\mu$m off the node and ends at rest, and one starting $50~\mu$m off axis in $z$ still receives 93\% of the on-axis exposure, because most of the push comes after the peak; with $w_0=1$~mm the same holds for $30~\mu$m and $100~\mu$m. After the pulse, however, the electrons move along $B_0$ at $0.05c$ to $0.4c$ and leave a millimetre-sized field region in nanoseconds, long before the radiative decay ($\tau_U\approx1~\mu$s). The Landau excitation survives this (motion along $B_0$ does not change it), but the readout must either confine the electrons axially, e.g.\ with the electrostatic well of a Penning trap \cite{Rogers1988} (the slowest electrons carry $\sim0.5$~keV along $z$), or detect the excited electrons downstream.
Radiation reaction is negligible: each electron radiates $0.19$~eV per pulse, $2\times10^{-8}$ of its oscillation energy per cycle, and the quantum parameter $\chi=\hbar\alpha/mc^3=3\times10^{-7}$. These prompt photons (about 1.5 per electron, at harmonics of $\omega_L$) are emitted within the 3~ps pulse and must be gated out of the readout. Their recoil on the Landau oscillator is part of the electromagnetic transition rate, Eq.~\eqref{UEM}.
The flux-compressed field changes by an amount comparable to its own value in about 1~$\mu$s near its peak \cite{Nakamura2018}, i.e.\ by $3\times10^{-6}$ during the pulse; the Landau levels follow adiabatically [$(\dot B/B)/\omega_c\approx6\times10^{-9}$], and the induced electric field ($2.5\times10^4$~V/m at 50~$\mu$m from the axis) causes a negligible drift. During the readout, however, the cyclotron line is chirped by the field change.
The shot must also be timed so that the field at the pulse lies in the stable band. Following the ramp of Fig.~\ref{fig-stability} at fixed field, the node stays stable throughout the pulse for $B_0\approx900$--$1070$~T. The upper limit is $\omega_c=\omega_L$, above which the ramp starts inside the first resonance tongue; the lower one is the edge of the stable region at full drive. The field need not peak in this window: it rises through it, and the laser can be fired as it does. Near the peak the window lasts of order $0.1~\mu$s, which sets the synchronization required between the laser and the flux compressor.
A further constraint is geometric. The beams propagate along $x$, perpendicular to $\vec B_0$, whereas the field of a flux compressor is enclosed by an imploding metal liner coaxial with $\vec B_0$, which in present designs is accessed optically only along its axis. The cyclotron photons can leave along the axis, but the laser beams need transverse access to a millimetre-sized focus, which present coils do not provide.

\textit{Thermal background}.
The Landau levels must start in their ground state. At 1000~T the level spacing is $\hbar\omega_c=0.116$~eV, i.e.\ $\hbar\omega_c/\kB=1340$~K, and the cyclotron wavelength is $10.7~\mu$m. Since the electrons relax radiatively in $1/\Gamma_c\approx2.6~\mu$s, they come to the temperature of their surroundings before the shot, with a thermal occupation $e^{-\hbar\omega_c/\kB T}$: $10^{-2}$ at 300~K, $3\times10^{-8}$ at 77~K, which equals the excitation by the Unruh effect per electron in one pulse, and $2\times10^{-12}$ at 50~K. The electrons and the walls they see must therefore be held well below 77~K, and the readout must reject thermal radiation near $10.7~\mu$m, which also lies close to the laser line.

\textit{Collisions}.
A collision with a residual gas molecule during the pulse randomizes the quiver momentum and leaves of order 100~keV in cyclotron motion; one after the pulse, during the readout, can also change the Landau level. Taking every collision as a false excitation, with cross-sections of at most $10^{-21}$~m$^2$ at the quiver energy and $10^{-20}$~m$^2$ at keV energies, the false rate stays below a tenth of the signal if the gas density is below $6\times10^{15}$~m$^{-3}$ during the 3~ps pulse and below $4\times10^{9}$~m$^{-3}$ over the microsecond readout. The second condition, about $10^{-11}$~Pa at room temperature, is the stricter one; it is met naturally in the cryopumped vacuum of the cold enclosure that the thermal background already requires. The collective modes of the sheet and the collisions between its own electrons are beyond the scope of this paper. The signal estimated below also treats the electrons as independent emitters, the single-electron rate being multiplied by their number. At $10^{24}$~m$^{-3}$ the electrons are about 10~nm apart, far closer than the cyclotron wavelength, so collective emission and reabsorption of the $10.7~\mu$m photons within the sheet may modify the readout; these effects are likewise left for future work.

\textit{Signal size}.
A sheet of $3\times10^8$ to $2\times10^9$ electrons yields 10 to 70 excited electrons per pulse. The flux compressor destroys its coil \cite{Nakamura2018}, so each field shot supports one laser pulse and the signal accumulates over shots, not over pulses. The excitations decay in $\tau_U\approx1.2~\mu$s by emitting cyclotron photons at $10.7~\mu$m; with a collection and detection efficiency $\eta$ a shot gives $10\eta$ to $70\eta$ counts, gated after the pulse to exclude its prompt harmonics. Since the cyclotron line lies only 7\% from the laser wavelength, the detector must also be shielded from scattered laser light, by a narrow-band filter and a gate that opens after the pulse, and must recover from it within a small fraction of $\tau_U$. Control shots without the laser measure the thermal and collisional background. The yield grows with the area of the sheet, which the focal radius limits: going from $w_0=0.5$ to 1~mm raises the pulse energy fourfold and the yield sevenfold. At fixed dimensionless design the yield per pulse is independent of $B_0$ while the pulse energy needed scales as $1/B_0$, so the highest available field minimizes the laser requirement.

The relaxation time $\tau_U=1/\Gamma_U$ is of the order of microseconds, much longer than the QED time scale and the laser pulse. The field quantum emitted with each Unruh excitation leaves during the pulse, where it is buried in the Larmor radiation. What is detected is the excitation it leaves behind, stored in the Landau levels and released as cyclotron photons after the laser is switched off, when the masking Larmor and other acceleration radiations have ceased \cite{Soda2022}.

\section{Conclusion}
We have evaluated the Unruh effect for the orbit that a laser standing wave actually produces, with an exact period average, and found agreement with the exactly solved oscillator detector where the parameters overlap. The temperature exceeds the Unruh value when the detector frequency is comparable to or above the proper oscillation frequency. The magnetic node on which this orbit relies is unstable for a free electron; a uniform magnetic field stabilizes it only within bands set by the proper acceleration and the detector frequency, which coincides with the cyclotron frequency. With a CO$_2$ laser at a peak proper acceleration of $7\times10^{22}$~m/s$^2$, a field of 1000~T lies in a stable band throughout the pulse, at an Unruh temperature of about 300~K; 1200~T is stable at full drive but crosses an instability tongue during the ramp. The parametric excitation of the Landau levels by the motion is reversible for smooth pulses and negligible for 3~ps pulses.

A single 3~ps pulse thus excites about $3\times10^{-8}$ of the electrons, or 10 to 70 in the sheet of $3\times10^8$ to $2\times10^9$ electrons that the focal spot can hold on the node. The excitation is stored for the radiative lifetime $\tau_U\approx1~\mu$s, long after the pulse and its prompt harmonics, and is released as cyclotron photons at 10.7~$\mu$m. Five requirements follow. First, the focal radius of 0.5--1~mm needed to keep the electrons on the node calls for 70--290~J per beam in a single smooth pulse, an order of magnitude above the 5--10~J of present single-pulse picosecond CO$_2$ lasers \cite{Polyanskiy2020}; up to 100~J has been extracted, but in a train of 3~ps pulses \cite{Haberberger2010}. Second, after the pulse the electrons stream along $B_0$ at $0.05c$ to $0.4c$, so they must be confined axially, for example in a Penning well, or the excited electrons must be detected downstream. Third, the Landau levels must start in their ground state: since $\hbar\omega_c/\kB=1340$~K at 1000~T, the thermal occupation is $2\times10^{-12}$ at 50~K but $3\times10^{-8}$, equal to the signal, at 77~K, so the electrons and their surroundings must be cold, and the readout must reject thermal radiation near 10.7~$\mu$m. Fourth, flux compression gives one pulse per field shot and chirps the cyclotron line during the readout; the laser must be synchronized to the compressor to a fraction of a microsecond, so that the field at the pulse lies in the stable window of about 900--1070~T, the detection must be gated over microseconds, and the signal accumulates over shots. Fifth, the beams cross $\vec B_0$ at right angles, so the coil must give transverse optical access to a millimetre-sized focus, which present flux-compression coils, accessed along their axis, do not; the cold, evacuated readout region must also function through the liner turnaround that follows the peak. Collisions with the residual gas add a vacuum requirement, below about $4\times10^9$~m$^{-3}$ during the readout, which a cryopumped cold enclosure meets; the collective modes of the sheet, its internal collisions and collective emission remain to be analysed.

None of these requirements changes the physics of the detector. The stability bands, the temperature and the transition rates depend only on the dimensionless orbit; at fixed dimensionless design the number of excitations per pulse is independent of $B_0$, while the pulse energy required scales as $1/B_0$. The magnetically stabilized node therefore turns the detection of Unruh radiation from a question of principle into a set of definite experimental targets in laser energy, synchronization, optical access to the field, confinement and cryogenic readout.

\acknowledgments
C. W. is grateful to the Cruickshank Trust, Scotland, for financial support.

\appendix
\section{Derivation of the master equation}
\label{app-derivation}

This appendix outlines how Eq.~\eqref{accdisi4r2} is obtained. It follows Ref.~\cite{Wang2022} and the influence-functional method of Refs.~\cite{Breuer2002, Oniga2016}.

\textit{Reduced dynamics}.
The reservoir is a real massless scalar field with Lagrangian density
\begin{eqnarray}
\LL_R
=
-\frac12\,\eta^{\mu\nu}\phi_{,\mu}\phi_{,\nu},
\label{app-Lsc}
\end{eqnarray}
where $\eta_{\mu\nu}=\text{diag}(-1,1,1,1)$ in the laboratory frame. Detector and field together are described by a density operator $\rho_T(t)$ that evolves as
\begin{eqnarray}
\frac{\dd}{\dd t} \rho_T(t)
&=&
\int\dd^3 x\,\LLL \rho_T(t)
\nppp
&=&
-\frac i \hbar \int\dd^3 x\, [\HH(x), \rho_T(t)],
\label{app-LvN}
\end{eqnarray}
with $\HH$ the total Hamiltonian density, $\LLL$ its Liouville superoperator and $x=(t,\vec x)$. From an initial time $t_0$ the solution is the time-ordered exponential
\begin{eqnarray}
\rho_T(t)
=
\T\exp\Big[\int_{t_0}^{t}\dd^4 x'\, \LLL(x') \Big] \rho_T(t_0).
\label{app-Texp}
\end{eqnarray}
The coupling is $\HH_I=-\phi\,Q$, with Liouville superoperator $\LLL_I$, where $Q(x)$ acts on the detector alone and satisfies $[Q(x),Q(x')]=0$ \cite{Breuer2002}. Tracing over the field gives the detector state $\rho=\tr_R(\rho_T)$, which in the interaction picture reads
\begin{eqnarray}
\rho(t)
=
\T_S \Big\{\!
\tr_R \!\Big[ \T_\phi
\exp\!\Big(\!
\int_{t_0}^{t}\!\! \dd^4 x' \LLL_I(x')\!
\Big) \rho(t_0) \Big]\!
\Big\},
\label{app-rho}
\end{eqnarray}
the time ordering having been factorized as $\T=\T_\phi\T_S$ into its field and detector parts. Under $\T_S$ the operators $Q$ commute, and the commutator of two field operators is a $c$-number, so Wick's theorem \cite{Itzykson1980} yields
\begin{eqnarray}
&&\!\!\!\!\!\!\!\!\!\!\!\!\!
\T_S
\Big\{
[\LLL_I(x),\LLL_I(x')]\, \rho
\Big\}
\nppp
&=&
-\frac{1}{\hbar^2}
\T_S
\Big\{
[\phi(x), \phi(x')][Q(x) Q(x'), \rho]
\Big\}.
\label{app-wick}
\end{eqnarray}

We take detector and field to be uncorrelated initially, $\rho_T(t_0)=\rho(t_0)\otimes\rho_R$, with $\rho_R$ a stationary Gaussian state such as the vacuum or a thermal state \cite{ferraro2005}. For a Gaussian reservoir the cumulant expansion of Eq.~\eqref{app-rho} stops at second order \cite{Breuer2002}, and with Eq.~\eqref{app-wick} the detector state obeys the non-Markovian equation
\begin{eqnarray}
\frac{\dd\rho}{\dd t}
&=&
-\frac{1}{2\hbar}\int_{t_0}^{t}\! \dd t'
\dd^3 x\,\dd^3 x'
\Big\{
i \DD(x,x')
\big[Q(x), \{Q(x'), \rho\}\big]
\nppp&&
+
\NN(x,x')
\big[Q(x), [Q(x'),\rho]\big]
\Big\},
\label{app-disi}
\end{eqnarray}
in which the reservoir enters only through its dissipation and noise kernels,
\begin{eqnarray}
\DD(x,x')
&=&
\frac{1}{i\hbar}\,
\langle[\phi(x), \phi(x')]\rangle_R ,
\nppp
\NN(x,x')
&=&
\frac{1}{\hbar}\,
\langle  \{ \phi(x) , \phi(x') \} \rangle_R ,
\label{app-kernels}
\end{eqnarray}
$\langle\cdots\rangle_R$ being the reservoir average. The electromagnetic version follows from the substitutions $\phi\to A_i$, $Q\to j_i$ and $\HH_I\to-A_ij_i$, with $A_i$ the vector potential and $j_i$ the current density \cite{Breuer2002}.

\textit{Detector on a worldline}.
We now insert the operator $Q$ of Eq.~\eqref{PARHI} and take the field to be in its vacuum in the laboratory frame. At times long after $\tau_0$, and on a scale coarse compared with the field correlation time, the Markov approximation of Eq.~\eqref{app-disi} gives, in proper time,
\begin{eqnarray}
\dot{\rho}
&=&
\frac{1}{16\pi^3}\!
\int_0^\infty\!\dd s\,
\Big\{
\big(
q\,\rho\,q^\dag
-
\rho\,q^\dag q
\big)
e^{-i\omega_0 s}
\nppp&&
+
\big(
q^\dag \rho\,q
-
\rho\,q\,q^\dag
\big)
e^{i\omega_0 s}
\Big\}
I(s,\tau)
+\hc,
\label{app-markov}
\end{eqnarray}
with $I(s,\tau)$ given by Eq.~\eqref{Ifunc} and $\hc$ the Hermitian conjugate. Where $I(s,\tau)$ may be replaced by its coarse-grained value $I(s)$, the integral over $s$ produces one-sided Fourier transforms,
\begin{eqnarray}
\dot{\rho}
&=&
\frac{1}{16\pi^3}
\Big\{
\tilde{I}^+(\omega_0)
\big(
q\,\rho\,q^\dag
-
\rho\,q^\dag q
\big)
\nppp&&
+
\tilde{I}^+(-\omega_0)
\big(
q^\dag \rho\,q
-
\rho\,q\,q^\dag
\big)
\Big\}
+\hc,
\label{app-onesided}
\end{eqnarray}
which are related to the full transform $\tilde I(\omega)$ by
\begin{eqnarray}
\tilde{I}^+(\omega)
=
\frac{1}{2}\,\tilde{I}(\omega)
+
\text{CP},
\label{app-CP}
\end{eqnarray}
CP standing for a Cauchy principal-value term. These terms are imaginary; they generate a unitary evolution of $\rho$ and are absorbed into a renormalized detector Hamiltonian \cite{Breuer2002}. What remains, written with the function $U$ of Eq.~\eqref{Ufunc}, is the master equation \eqref{accdisi4r2}.

\end{document}